\documentclass[conference]{IEEEtran}
\IEEEoverridecommandlockouts
\usepackage{cite}
\usepackage{amsmath,amssymb,amsfonts}
\usepackage{graphicx}
\usepackage{booktabs}
\usepackage{multirow}
\usepackage{rotating}
\usepackage{textcomp}
\usepackage{xcolor}
\usepackage[hidelinks]{hyperref}
\usepackage{stfloats}
\usepackage{placeins}
\usepackage{verbatim}

\graphicspath{{figures/}{./}}
\newcommand{\ms}{\,ms}
\newcommand{\us}{\,$\mu$s}

\begin{document}

\title{Beyond Signature Speed:\\
Post-Quantum Attestation for Large-Scale PLC Deployments}

\author{
\thanks{This work was performed under the following financial assistance award
70NANB25H136 from U.S. Department of Commerce, National Institute of Standards
and Technology}
\IEEEauthorblockN{
Rishabh Das,
Gerald Agendia,
Jibriel Adjei
}
\IEEEauthorblockA{
J. Warren McClure School of Emerging Communication Technologies, Scripps College of Communication\\
Ohio University, Athens, OH, USA\\
\{rishabh.das, ga097624, ja501625\}@ohio.edu
}\vspace{-.9cm}
}

\maketitle

\begin{abstract}
Programmable logic controllers (PLCs) often remain in service for decades, which complicates the migration from quantum-vulnerable signatures. We present a controller-mediated post-quantum attestation system for OpenPLC and evaluate how protocol security, signature performance, state management, and concurrency affect multi-PLC deployments. The system uses a canonical length-prefixed report, per-PLC identity binding, freshness checks, and a strict decoder. The protocol rejects replay, rollback, cross-device, downgrade, and malformed-input attacks, and its decoder processes 4.54 billion inputs during a six-hour sanitizer-guided fuzzing campaign without an observed crash or sanitizer violation. We benchmark ML-DSA, SLH-DSA, LMS/HSS, XMSS, and Ed25519 in process on identical hardware setups. In the multi-PLC scalability study, ML-DSA sustains at least 3{,}630 attestations/s at 4{,}000 PLCs, while SLH-DSA-128f saturates at 87 attestations/s. Stateful signatures scale across independent per-PLC keys, after which synchronous state persistence becomes a limiting factor. A separate co-location experiment observes no 10 ms deadline miss across 700{,}000 control cycles. The results show that post-quantum PLC attestation depends on cryptographic cost, per-PLC key concurrency, persistent-state management, and network conditions.
\end{abstract}

\begin{IEEEkeywords}
post-quantum cryptography, hash-based signatures, SLH-DSA, LMS, XMSS, remote attestation,
PLC, industrial control systems, scalability.
\end{IEEEkeywords}

\section{Introduction}
A quantum computer running Shor's algorithm can potentially break the RSA and elliptic-curve signatures used to authenticate firmware and software today~\cite{shor}. PLCs execute control logic that reads sensor inputs and sends commands to actuators that control processes in manufacturing, energy, water, and other industrial systems. Because operators often keep PLC hardware, firmware, and trust roots in service for decades, replacing quantum-vulnerable signatures in PLC deployments presents a long-term migration challenge. The service life requires PLC operators to adopt signature schemes that can maintain authentication as quantum capabilities develop \cite{cnsa2}. Maintaining authentication matters because attackers can target the control logic that governs physical processes. Stuxnet demonstrated this risk by modifying centrifuge control logic while concealing the changes from operators~\cite{stuxnet}. Remote attestation addresses this problem by allowing a verifier to assess a PLC's reported software state and detect unauthorized changes. However, the signatures that authenticate attestation evidence must also resist quantum attacks, making the choice of a post-quantum signature scheme a system-design decision rather than only a cryptographic choice.

NIST has standardized several post-quantum signature schemes that address the cryptographic requirement. NIST standardized ML-DSA in FIPS~204~\cite{fips204}, the stateless hash-based SLH-DSA in FIPS~205~\cite{fips205}, and the stateful hash-based LMS and XMSS schemes in SP~800-208~\cite{sp800208,rfc8554,rfc8391}. The hash-based schemes base their security on hash-function assumptions, but their state models create different deployment costs. SLH-DSA avoids signer state but produces larger signatures and requires more signing computation. LMS and XMSS reduce signature size but require the signer to track one-time-signature state and prevent leaf reuse or rollback. The algorithms affect signature latency, communication overhead, state management, and key lifetime, limiting the number of PLCs that an industrial deployment can support.

Prior PQC evaluations do not show how signature choice affects a PLC attestation system as a whole. Studies of PQC in TLS and post-quantum certificates measure cryptographic and communication costs~\cite{oqs,kampanakis}, but they do not evaluate device identity, freshness, stateful key management, multi-PLC operation, and cyclic control within one attestation architecture. A complete evaluation must therefore connect signature cost with protocol latency, system throughput, state management, and control-task timing. We address this gap by implementing a controller-mediated PQ attestation system for OpenPLC \cite{openplc, alvesicss, dasmulti} and evaluating its behavior from individual signature operations to large-scale multi-PLC execution. We make four contributions:

\begin{itemize}

\item We design an \textbf{attestation protocol} (\S\ref{sec:proto}) that enforces
device binding, freshness, rollback protection, and algorithm policy. The protocol rejects
the evaluated attack classes, and its decoder processes more than \textbf{4.5 billion}
fuzzing inputs without an observed crash or sanitizer violation.

\item We provide an \textbf{in-process benchmark} (\S\ref{sec:bench}) of ML-DSA,
SLH-DSA, LMS/HSS, XMSS, and Ed25519 on identical ARM platforms.

\item We evaluate \textbf{multi-PLC attestation scalability} (\S\ref{sec:fleet}) using independent per-PLC keys and state to determine how signing cost, concurrent requests, and state persistence constrain the number of PLCs that an industrial deployment can support.

\item We evaluate \textbf{cyclic-control timing under concurrent attestation} (\S\ref{sec:rt}) to determine whether post-quantum attestation interferes with the real-time requirements of PLC control tasks.

\end{itemize}

\section{Background and Related Work}
NIST standardized ML-DSA in FIPS~204~\cite{fips204}, the stateless hash-based
SLH-DSA in FIPS~205~\cite{fips205}, and the stateful hash-based LMS and XMSS
schemes in SP~800-208~\cite{sp800208}, based on LMS~\cite{rfc8554} and
XMSS~\cite{rfc8391}. SLH-DSA avoids signer state but produces signatures of
approximately 8--17\,kB. LMS and XMSS require the signer to manage one-time-key
state and prevent leaf reuse or rollback, while supporting at most $2^h$
signatures for a tree of height $h$. Signature choice therefore affects
computation, communication, state management, and key lifetime in an
attestation system.

Prior work has examined post-quantum attestation and large-scale attestation
separately. Liu \emph{et al.}~\cite{liu18} developed a PQ-capable attestation
protocol for low-end provers, while SEDA~\cite{seda} and SANA~\cite{sana}
scaled collective and swarm attestation to thousands of devices using classical
cryptographic primitives. PLC security research also shows the need for
authenticated software-state reporting. Basnight \emph{et al.}~\cite{basnight13}
demonstrated firmware modification attacks, and Yoo and Ahmed~\cite{yoo19}
demonstrated control-logic injection attacks. OpenPLC~\cite{openplc} relies on
an MD5-based program-integrity check, while Alsabbagh
\emph{et al.}~\cite{alsabbagh24} identified authentication,
cleartext-transmission, and replay weaknesses.

Stateful hash-based signatures (HBS) introduce additional deployment requirements that existing PLC attestation studies have not evaluated. SP~800-208~\cite{sp800208} prohibits reuse
of a one-time leaf, while the IETF state and backup management
draft~\cite{wiggers24} recommends dedicated cryptographic hardware and advises
many applications to prefer stateless schemes. Existing work does not establish
how signature computation, concurrent signing, and state persistence affect
multi-PLC attestation or whether post-quantum attestation interferes with cyclic
control execution. We address the gap by evaluating post-quantum attestation
from individual signature operations to multi-PLC scalability and control-task
timing, while accounting for state persistence and process-launch overhead
(\S\ref{sec:bench}).

\section{Threat Model}
We assume four adversaries: (i) a \emph{quantum adversary} capable of breaking classical signatures; (ii) a \emph{software-state adversary} that modifies or replays the state reported for attestation; (iii) a \emph{rollback adversary} that presents an older authenticated state; and (iv) a \emph{network adversary} that forges, replays, truncates, downgrades, or reorders attestation messages. We exclude physical credential extraction, post-measurement memory attacks, denial of service, and compromise of the trusted measurement agent or attestation controller.

\begin{figure}[!t]
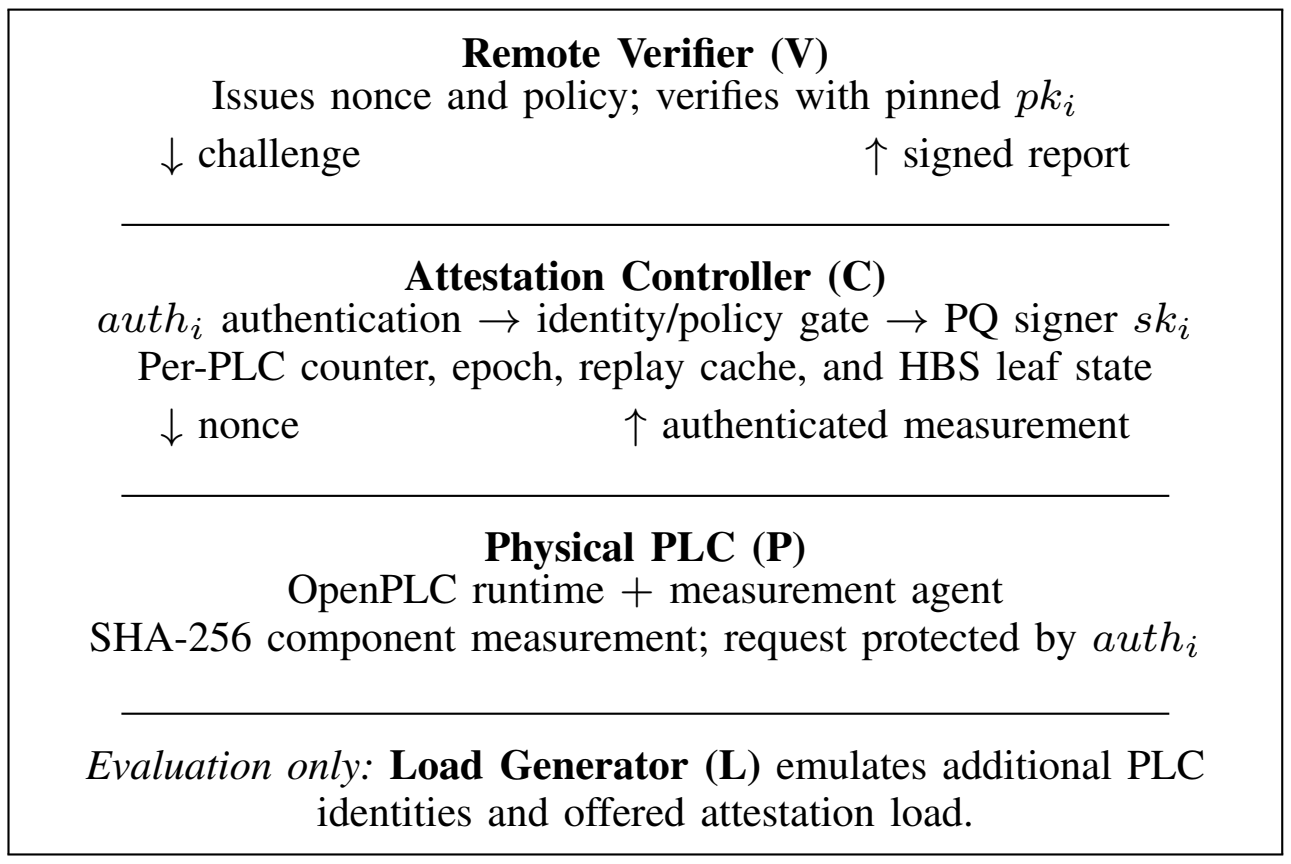

\centering
\footnotesize
\setlength{\fboxsep}{5pt}
\fbox{\begin{minipage}{0.91\columnwidth}
\centering
\textbf{Remote Verifier (V)}\\[-1pt]
Issues nonce and policy; verifies with pinned $pk_i$\\[2pt]

\makebox[0.82\linewidth][s]{
    $\downarrow$ challenge
    \hfill
    $\uparrow$ signed report
}\\[2pt]

\rule{0.86\linewidth}{0.4pt}\\[3pt]

\textbf{Attestation Controller (C)}\\[-1pt]
$auth_i$ authentication
$\rightarrow$ identity/policy gate
$\rightarrow$ PQ signer $sk_i$\\
Per-PLC counter, epoch, replay cache, and HBS leaf state\\[2pt]

\makebox[0.82\linewidth][s]{
    $\downarrow$ nonce
    \hfill
    $\uparrow$ authenticated measurement
}\\[2pt]

\rule{0.86\linewidth}{0.4pt}\\[3pt]

\textbf{Physical PLC (P)}\\[-1pt]
OpenPLC runtime $+$ measurement agent\\
SHA-256 component measurement; request protected by $auth_i$\\[3pt]

\rule{0.86\linewidth}{0.4pt}\\[3pt]

\textit{Evaluation only:}
\textbf{Load Generator (L)} emulates additional PLC identities
and offered attestation load.
\end{minipage}}

\caption{Attestation architecture and identity model. }
\label{fig:arch}
\end{figure}

\section{Architecture and identity model} \label{sec:arch}

The architecture defines four logical roles (Fig.~\ref{fig:arch}). \textbf{P} is the OpenPLC
prover whose software state is measured. \textbf{C} is the attestation controller that stores
per-PLC signing keys and generates post-quantum signatures. \textbf{V} is the remote verifier
that validates attestation reports. \textbf{L} is a load generator used only to emulate
additional PLCs during scalability experiments. P computes a directory-based SHA-256
measurement over sorted per-component $(\text{path},\text{digest})$ pairs. A modified, deleted,
or added file therefore changes the resulting measurement.

The architecture assigns a separate attestation identity to each PLC. PLC~$i$ has a PQ
attestation keypair with private key $sk_i$ stored on C and public key $pk_i$ available to V.
PLC~$i$ also shares an HMAC credential $auth_i$ with C to authenticate attestation requests
and bind them to the PLC identity. C maintains an independent counter, key epoch, minimum
security version, stateful-signature state, and replay-cache namespace for each PLC. An
attestation request carries
$\{$plc\_id, epoch, counter, security version, measurement, nonce,
$\mathrm{HMAC}_{auth_i}\}$. C resolves the PLC identity, verifies the credential and policy,
and then signs the report with $sk_i$. Per-PLC identity and state allow C to reject replayed,
stale, or cross-device requests before generating a signature (\S\ref{sec:proto}).

\textbf{\textit{Attestation boundary:}} The architecture uses controller-mediated signing, C performs
the PQ signing operation rather than P. P supplies the software measurement, while C
authenticates the request and signs the reported measurement. C does not independently
measure P's storage or memory. The resulting attestation therefore establishes the
authenticity and freshness of the reported measurement under the assumption that the
measurement agent and its credential remain trusted. A compromised privileged software
stack could supply a valid measurement of unmodified shadow data, so the protocol does not
provide hardware-rooted platform integrity. V may compare the authenticated measurement
against deployment-specific reference values, but automated reference-value appraisal falls
outside the scope of the evaluation.

\begin{table}[!t]
\caption{Protocol Attacks and Rejection Mechanisms}
\label{tab:attacks}
\centering
\footnotesize
\setlength{\tabcolsep}{3pt}
\begin{tabular}{@{}llc l@{}}
\toprule
& \textbf{Attack} & \textbf{Sig.\ valid?} & \textbf{Rejected by} \\
\midrule
\multirow{5}{*}{\rotatebox{90}{\scriptsize crypto}}
& Measurement modified after signing & No  & signature verif. \\
& Counter modified after signing     & No  & signature verif. \\
& Security version modified after sig.\ & No & signature verif. \\
& Device ID modified after signing   & No  & signature verif. \\
& Signature truncated                & No  & signature verif. \\
\midrule
\multirow{9}{*}{\rotatebox{90}{\scriptsize semantic / policy}}
& Old signed report replayed         & Yes & replay cache \\
& Previously valid nonce             & Yes & nonce freshness \\
& Lower signed security version      & Yes & version policy \\
& Lower signed boot counter          & Yes & counter policy \\
& Duplicate signed attest.\ counter  & Yes & counter policy \\
& Previous key epoch                 & Yes & epoch policy \\
& Valid but disallowed param.\ set   & Yes & algorithm allowlist \\
& Valid report for another PLC       & Yes & device binding \\
& Old report after verifier restart  & Yes & nonce freshness \\
\midrule
\multicolumn{2}{@{}l}{Malformed input (truncation, trailing bytes,} & --- & strict decoder \\
\multicolumn{2}{@{}l}{~~declared-length, unknown version)} & & \\
\bottomrule
\end{tabular}
\end{table}

\section{Evaluation}
\subsection{Experimental Setup}
We implement the attestation system on OpenPLC~v3 \cite{openplc, dasmulti, alvesicss}. The signature layer supports
ML-DSA and SLH-DSA through liboqs~\cite{oqs}, LMS/HSS through the Cisco
\texttt{hash-sigs} library~\cite{hashsigs}, XMSS through the RFC~8391 reference
implementation with the BDS fast core~\cite{rfc8391}, and Ed25519 through OpenSSL
as a classical reference. We implement the attestation report in C using a canonical,
length-prefixed binary encoding with a domain-separation tag
(\S\ref{sec:proto}). The implementation signs, decodes, and fuzzes the same encoded
report. The benchmark and real-time experiments also execute in-process C linked
directly against the signature libraries, while a TCP attestation server and
load-generating client support the multi-PLC experiments.

We deploy the system on two Raspberry~Pi~5 devices with four-core Cortex-A76
processors and 8\,GB of memory connected through a Gigabit LAN. Prover
\textbf{P} runs Debian~12, OpenSSL~3.0, and OpenPLC and hosts the standalone
signature and co-location experiments. Attestation controller \textbf{C} runs
Debian~13 and OpenSSL~3.5 and hosts the controller and the logically separate
verifier role. The deployment therefore maps the logical architecture in
Fig.~\ref{fig:arch} to two physical devices while retaining separate controller
and verifier functions.

The experiments use fixed processor configurations to control measurement
variance. We run the standalone signature and real-time experiments on
\textbf{P} at 1500\,MHz to prevent thermal throttling observed at higher clock
rates. We run the networked multi-PLC experiments on \textbf{C} at its stock
2400\,MHz and report the processor frequency with the corresponding results.
For every run, the experiment runner records the code version, random seed, CPU
affinity, temperature, and throttling state and excludes samples affected by
thermal throttling. The LMS/HSS/XMSS experiments use filesystem-backed state
files to measure software and persistence costs.

\subsection{Evaluating Protocol Robustness}
\label{sec:proto}

\begin{table}[!t]
\caption{Device Binding and Per-PLC State Isolation}
\label{tab:fleet}
\centering
\footnotesize
\setlength{\tabcolsep}{4pt}
\begin{tabular}{@{}ll@{}}
\toprule
\textbf{Test} & \textbf{Result} \\
\midrule
A requests as B (id/epoch/counter/meas.)   & Reject before signing \\
Unknown PLC identity                       & Reject before signing \\
Different PLCs, interleaved                 & Independent state \\
Counter collision across PLCs              & Both accepted \\
One PLC rollback / rotation / exhaustion    & Others unaffected \\
Nonce reused across two PLCs                & Accepted (namespaced) \\
Nonce reused within one PLC                 & Rejected \\
Stateful leaf indices (per key)            & Unique + sequential \\
\bottomrule
\end{tabular}
\end{table}

Attestation reports must remain trustworthy even when an attacker can replay, modify, or misuse them. Post-quantum signatures protect report integrity, but the protocol must also enforce freshness, device binding, and policy checks. We therefore evaluate three properties: protocol attack rejection, decoder robustness, and per-PLC identity and state isolation.

For protocol attack rejection, we use the fixed-schema, length-prefixed report and construct the attack cases in Table~\ref{tab:attacks}. The report binds the signature to the PLC identity, algorithm parameters, software measurement, counters, key epoch, verifier nonce, and security version. We separate the tests into \emph{cryptographic-integrity attacks}, which modify signed data, and \emph{semantic-policy attacks}, which retain a valid signature but violate freshness, rollback, algorithm, or device-binding policies. To evaluate decoder robustness, we compile the decoder with AddressSanitizer and UndefinedBehaviorSanitizer and fuzz it with libFuzzer for six hours using a 30-file structured corpus. We also evaluate identity and state isolation by using the load generator to emulate independent PLC identities and submit cross-device, interleaved, replay, rollback, rotation, and key-exhaustion cases listed in Table~\ref{tab:fleet}.

The verifier rejects every evaluated cryptographic-integrity and semantic-policy attack. The fuzzing campaign executes \textbf{4.54 billion} inputs at approximately $210$,k/s and reaches 112 edges. We observe no crash, sanitizer violation, out-of-bounds access, or undefined behavior, and malformed inputs return defined error codes. In the multi-PLC tests, the controller rejects cross-device requests before signing and maintains independent counters, replay state, and stateful-signature state for each PLC. All audited stateful signatures use unique and sequential leaf indices within their corresponding keys.

The results show that the protocol enforces integrity, freshness, device binding, and per-PLC state isolation while safely processing the evaluated malformed inputs. We next evaluate the computational and communication costs introduced by the post-quantum signature schemes.

\begin{figure*}[!t]
\centering
\includegraphics[width=0.92\textwidth]{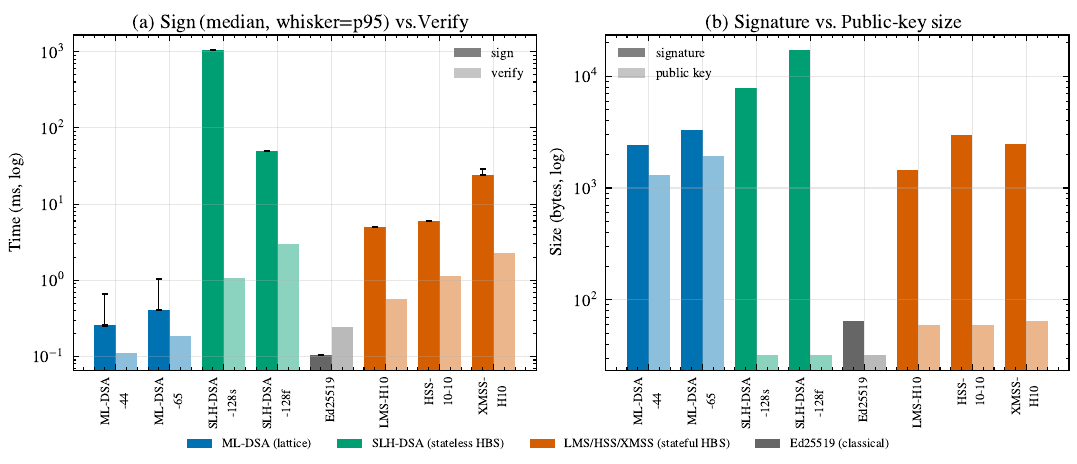}
\caption{In-process signature benchmark at 1500\,MHz. 
(a) Signing and verification time; 
(b) signature and public-key size. Whiskers show p95.}
\label{fig:bench}
\end{figure*}
\subsection{Post-Quantum Signature Performance}
\label{sec:bench}
Signature performance determines the computational cost of post-quantum attestation. We therefore measure the signing and verification costs of each evaluated signature scheme before examining complete attestation latency and scalability.

We benchmark the schemes in process because launching a cryptographic CLI adds $3.8$\ms{} per operation on the testbed and can distort sub-millisecond measurements. We pin the benchmark to an isolated core and perform a warm-up before measurement. For ML-DSA, Ed25519, LMS, HSS, and XMSS, we measure $1000$ signing and $1000$ verification operations across five independently generated keys, producing $5000$ samples per operation. We collect $1500$ samples for SLH-DSA-128f and $300$ for SLH-DSA-128s because of their longer signing times. Before benchmarking, we validate LMS/HSS against the RFC~8554 test vectors and ML-DSA against the liboqs KAT digests. We validate SLH-DSA and XMSS through sign--verify round trips and tamper rejection because the evaluated implementations do not provide comparable pass/fail vector sets.

Fig.~\ref{fig:bench} and Table~\ref{tab:bench} report the results. ML-DSA requires $0.26$--$0.41$\ms{} for signing. LMS/HSS requires $5$--$6$\ms{}, XMSS requires $24$\ms{}, SLH-DSA-128f requires $50$\ms{}, and SLH-DSA-128s requires more than 1s. Verification remains within a few milliseconds across the evaluated schemes. The signature sizes also differ substantially. LMS-H10 produces a $1456$ B signature, while SLH-DSA-128f produces a $17088$ B signature. However, LMS-H10 is stateful and each key supports only $2^h$ signatures.

The results show that signature choice affects both computation and communication cost, while stateful schemes also impose finite key capacity. We use these measurements next to determine how signature cost and signature size contribute to end-to-end attestation latency.

\begin{table}[!t]
\caption{In-Process Signature Benchmark at 1500MHz CPU Frequency}
\label{tab:bench}
\centering
\footnotesize
\setlength{\tabcolsep}{3.5pt}
\begin{tabular}{@{}lrrrrl@{}}
\toprule
\textbf{Scheme} & \textbf{Sig} & \textbf{PK} & \textbf{Sign} & \textbf{Vfy} & \textbf{Max} \\
                & (B)          & (B)         & (ms)          & (ms)         & \textbf{sigs} \\
\midrule
Ed25519 (classical)  & 64    & 32   & 0.10 & 0.25 & $\infty$ \\
ML-DSA-44            & 2420  & 1312 & 0.26 & 0.11 & $\infty$ \\
ML-DSA-65            & 3309  & 1952 & 0.41 & 0.18 & $\infty$ \\
SLH-DSA-128f         & 17088 & 32   & 50.3 & 2.97 & $\infty$ \\
SLH-DSA-128s         & 7856  & 32   & 1044 & 1.07 & $\infty$ \\
LMS-H10              & 1456  & 60   & 4.96 & 0.57 & $2^{10}$ \\
HSS-10/10            & 2964  & 60   & 5.98 & 1.14 & $2^{20}$ \\
XMSS-H10             & 2500  & 64   & 24.0 & 2.30 & $2^{10}$ \\
\bottomrule
\end{tabular}
\end{table}

\begin{table}[!t]
\caption{Median Attestation RTT Decomposition over Gigabit LAN in milli-seconds}
\label{tab:rtt}
\centering
\footnotesize
\setlength{\tabcolsep}{3pt}
\begin{tabular}{@{}lrrrrrr@{}}
\toprule
\textbf{Scheme} & \textbf{Digest}$^\dagger$ & \textbf{Enc.} & \textbf{Sign} & \textbf{Transp.} &
\textbf{Verify} & \textbf{RTT} \\
\midrule
ML-DSA-44    & 0.005 & 0.001 & 0.13  & 2.61 & 0.11 & 2.74 \\
ML-DSA-65    & 0.005 & 0.001 & 0.34  & 2.58 & 0.18 & 2.76 \\
SLH-DSA-128f & 0.008 & 0.001 & 31.5  & 4.20 & 2.97 & 35.8 \\
SLH-DSA-128s & 0.021 & 0.002 & 657.3 & 2.83 & 1.07 & 660.3 \\
\bottomrule
\end{tabular}

\vspace{2pt}
\parbox{\columnwidth}{\scriptsize $^\dagger$Digest refresh over a 4\,KiB cached representation;
complete-image remeasurement is outside this RTT decomposition.}
\end{table}

\begin{figure*}[!t]
\centering
\includegraphics[width=0.92\textwidth]{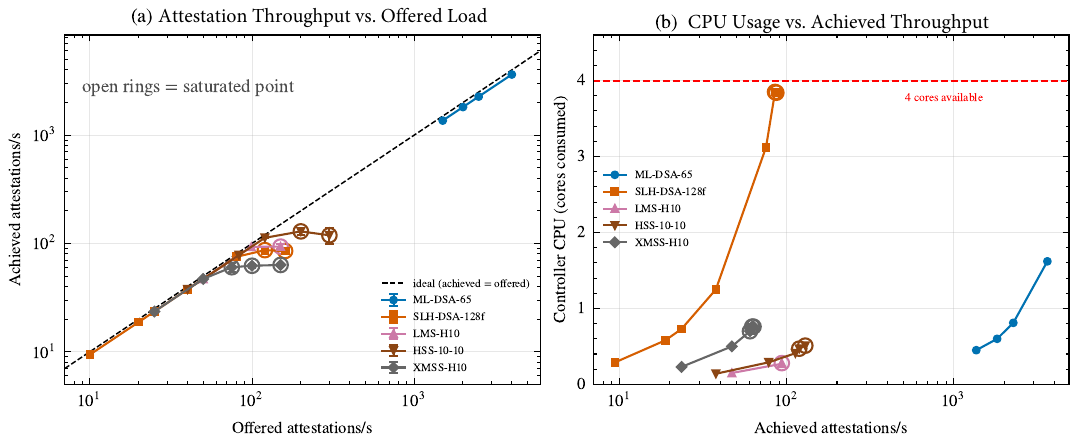}
\vspace{-.3cm}
\caption{Multi-PLC attestation throughput under increasing load. 
(a) Achieved versus offered throughput with 95\% confidence intervals; 
(b) controller CPU utilization at each achieved rate. Open rings mark saturated points.}
\label{fig:sat}
\vspace{-.5 cm}
\end{figure*}

\begin{figure*}[!t]
\centering
\includegraphics[width=0.92\textwidth]{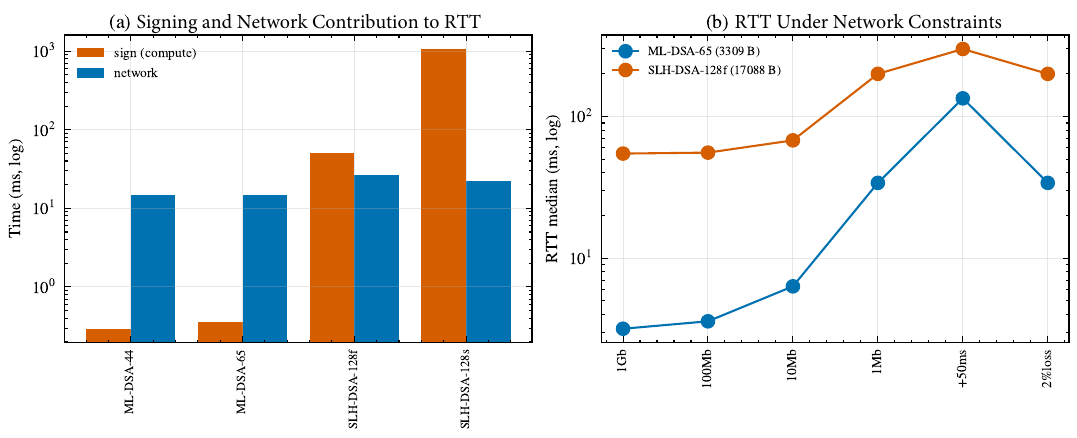}
\vspace{-.3cm}
\caption{(a) Attestation RTT decomposition into signing and network costs. 
(b) RTT under emulated link conditions for ML-DSA-65 and SLH-DSA-128f.}
\label{fig:rttnet}
\vspace{-.5cm}
\end{figure*}

\subsection{End-to-End Attestation Performance}
\label{sec:net}

The signature benchmark measures the computation and signature-size costs of each scheme. These costs contribute to attestation latency, but they do not capture the complete round-trip time. Measurement, transport, verification, and policy processing also add latency. We therefore measure end-to-end attestation latency and determine which stages dominate under different network conditions.
We instrument each attestation request and decompose the round-trip time as

\[
\begin{aligned}
T_{\mathrm{total}} ={}&
T_{\mathrm{decode}} +
T_{\mathrm{measure}} +
T_{\mathrm{encode}} +
T_{\mathrm{sign}} \\
&+
T_{\mathrm{transport}} +
T_{\mathrm{verify}} +
T_{\mathrm{policy}} .
\end{aligned}
\]

The server records the processing stages. We compute $T_{\mathrm{transport}}$ as the residual network cost, including TCP connection setup and teardown. We first measure the decomposition over the Gigabit LAN. We then use \texttt{tc/netem} to evaluate the effect of constrained network conditions. The digest stage refreshes a 4KiB cached representation, and does not read the complete software image, so the measurements represent cached or incremental measurement.

Table~\ref{tab:rtt} reports the LAN results. Decoding, measurement, encoding, and policy processing remain at the microsecond scale. Transport requires $2.6$--$4.2$\ms{}. Signing ranges from $0.13$\ms{} for ML-DSA-44 to $657$\ms{} for SLH-DSA-128s. Signing accounts for $88$--$99\%$ of the measured round-trip time for the evaluated hash-based schemes.

We then evaluate how network constraints change the latency contribution. Fig.~\ref{fig:rttnet}b shows that transporting the $17$kB SLH-DSA-128f signature requires $5.0$\ms{} at $100$Mb/s and $17.3$\ms{} at $10$Mb/s, both below its $31.6$\ms{} signing time. At $1$Mb/s, transport increases to $149$\ms{} and exceeds the signing cost. ML-DSA-65 becomes transport-bound under the evaluated constrained links because its $3.3$kB signature is paired with sub-millisecond signing.

The results show that the dominant attestation cost depends on both signature computation and network capacity. We next evaluate how these costs affect throughput as concurrent attestation load increases.

\begin{table}[!t]
\caption{Stateful Throughput with Independent Per-PLC Keys}
\label{tab:keys}
\centering
\footnotesize
\setlength{\tabcolsep}{5pt}
\begin{tabular}{@{}lrrrr@{}}
\toprule
\textbf{Keys} & \multicolumn{2}{c}{\textbf{HSS-10/10}} & \multicolumn{2}{c}{\textbf{LMS-H10}} \\
              & att/s & speed-up & att/s & speed-up \\
\midrule
1 & 118.1 & 1.00$\times$ & 97.5  & 1.00$\times$ \\
2 & 157.8 & 1.34$\times$ & 227.6 & 2.33$\times$ \\
4 & 240.9 & 2.04$\times$ & 308.8 & 3.17$\times$ \\
8 & \textbf{275.0} & \textbf{2.33$\times$} & \textbf{321.6} & \textbf{3.30$\times$} \\
\bottomrule
\end{tabular}

\vspace{2pt}
\parbox{\columnwidth}{\scriptsize Five trials per point at an offered load of approximately $402$ att/s.
At $K{=}8$, the controller uses $1.00$ of $4$ cores; the observed flattening is
consistent with the measured storage-persistence cost ($\approx217$
\texttt{fsync}/s), but the experiment does not establish a throughput ceiling.}
\vspace{-.5cm}
\end{table}

\subsection{Multi-PLC Attestation Scalability}
\label{sec:fleet}

The end-to-end latency results measure the cost of individual attestations. They do not show how throughput changes as more PLCs request attestation concurrently. We therefore increase the offered attestation load and measure how each signature scheme scales.

We run 24 workload configurations with five trials per configuration. Each 10s trial uses a fresh key and distributes emulated PLC requests across three load-generator processes. Clients begin sending requests during the first second to avoid synchronized bursts. We define saturation as the first workload where the achieved rate falls below $85\%$ of the offered rate.

Table~\ref{tab:sat} and Fig.~\ref{fig:sat} report the throughput results. ML-DSA-65 does not saturate within the scheduled workload range. At $N=4000$, the controller delivers $3{,}630$ att/s with zero drops, a $3.0$\ms{} median latency, a $14$\ms{} p99 latency, and $1.62$ of four CPU cores in use. A separate flood experiment reaches at least $8{,}345$ att/s without establishing a throughput ceiling. SLH-DSA-128f saturates at $87$ att/s and uses $3.84$ of four CPU cores.

The shared-key stateful controls reach $94$ att/s for LMS-H10, $129$ att/s for HSS-10/10, and $63$ att/s for XMSS-H10. In each control, all PLCs use the same stateful key. The controller must therefore process the signing operations serially.

The results show that SLH-DSA-128f becomes CPU-limited, while shared state serializes stateful signing. The intended architecture assigns independent signing state to each PLC, so we next evaluate whether independent per-PLC keys remove the shared-key serialization constraint.

\begin{table}[!t]
\caption{Observed Attestation Saturation Points}
\label{tab:sat}
\centering
\footnotesize
\setlength{\tabcolsep}{3pt}
\begin{tabular}{@{}lrrrrl@{}}
\toprule
\textbf{Scheme} & \textbf{Rate} & \textbf{p50} & \textbf{p99} & \textbf{Cores} &
\textbf{Limited by} \\
                & (att/s)          & (ms)         & (ms)         & used            & \\
\midrule
ML-DSA-65    & $\geq$3630 & 3    & 14   & 1.62 & not saturated \\
SLH-DSA-128f & 87         & 1364 & 1479 & 3.84 & CPU \\
LMS-H10      & 94         & 250  & 1832 & 0.28 & serialization \\
HSS-10/10    & 129        & 1441 & 3461 & 0.51 & serialization \\
XMSS-H10     & 63         & 2362 & 2788 & 0.76 & serialization \\
\bottomrule
\end{tabular}

\vspace{2pt}
\parbox{\columnwidth}{\scriptsize Five trials per point. Stateful rows use a shared-key stress configuration and do not
represent per-PLC deployment capacity; results with independent per-PLC keys appear in
Table~\ref{tab:keys}. The drop rate is $0.00\%$ at all reported saturation points except
HSS-10/10 at $N{=}300$ ($1.49\%$). Below saturation, the achieved/offered ratio remains at
$91$--$94\%$ because clients start over the first second of each 10\,s trial; with zero drops,
the difference reflects the start-up distribution rather than controller capacity.}
\vspace{-.5cm}
\end{table}

\subsection{Stateful Signing Concurrency and Persistence}
\label{sec:stateful}

The shared-key controls show that stateful signing is serialized when PLCs use the same key. We therefore test whether independent per-PLC keys increase stateful signing throughput. We also examine what limits throughput after shared-key serialization is removed.

The controller maintains $K$ independent stateful keys. Each key has its own mutex and durable state file, and the controller selects the key according to PLC identity. We evaluate $K={1,2,4,8}$ at a fixed offered load of approximately $402$ att/s with five trials per configuration.

Table~\ref{tab:keys} reports the throughput results. LMS-H10 increases from $97.5$ att/s at $K=1$ to $321.6$ att/s at $K=8$, a $3.30\times$ increase. HSS-10/10 increases from $118.1$ to $275.0$ att/s, a $2.33\times$ increase. For LMS-H10, the trial-to-trial standard deviation decreases from $36.6$ to $2.0$ att/s, and the $7.8$--$9.1\%$ drop rate observed at $K=1$ disappears. The results show that independent keys allow stateful signing operations to execute concurrently.

Throughput begins to flatten by $K=8$. We therefore measure the cost of persistent state updates on the same filesystem. A 4KiB \texttt{write}+\texttt{fsync} operation requires a median of $4.61$\ms{}, equivalent to approximately $217$ durable writes/s per stream. Synchronous persistence adds $4.9$--$6.1$\ms{} to each stateful signature. The measured persistence cost is consistent with the observed throughput flattening, although the experiment does not establish a storage throughput ceiling.

Stateful signatures also have finite key lifetimes. At one attestation per second, a key with $2^{10}$ signatures lasts approximately $17$ minutes. The $2^{20}$ capacity of HSS-10/10 lasts approximately $291$ hours. In the key-exhaustion experiment, the controller consumes every leaf exactly once and restores signing service in $39.6$\ms{}. The recovery measurement excludes secure key generation, key distribution, and crash recovery.

The results show that stateful attestation depends on independent key concurrency, persistent-state cost, and key lifetime. Having characterized the scalability constraints of stateful signing, we next evaluate whether concurrent post-quantum attestation interferes with PLC control timing.

\subsection{Real-Time Control Under Post-Quantum Attestation}
\label{sec:rt}

The scalability experiments measure attestation throughput, but they do not show whether signing activity can disrupt PLC control timing. In the deployed architecture, controller \textbf{C} performs the signing operation. We therefore use a conservative co-location experiment that runs signing and control execution together on prover \textbf{P}. This configuration tests the timing impact when both workloads share the same computing platform.

We use a 10\ms{} \texttt{SCHED\_FIFO} PLC-like scan with priority~80. We define a deadline miss as a scan response time above 10\ms{}. Each scan reads inputs, executes ladder-style logic, updates outputs, and services a Modbus/TCP register image. We evaluate seven configurations: baseline control execution, measurement at 1Hz, ML-DSA signing at 1Hz on a separate core, SLH-DSA signing at 1Hz on a separate core, maximum-rate SLH-DSA signing on a separate core, maximum-rate SLH-DSA signing on the control core, and maximum-rate SLH-DSA signing on the control core with concurrent Modbus polling. We run each configuration for $10^5$ control cycles, producing $7\times10^5$ cycles in total. The kernel uses \texttt{CONFIG\_PREEMPT}, so the experiment evaluates real-time-priority scheduling rather than hard real-time execution.

\begin{figure*}[!t]
\centering
\includegraphics[width=0.92\textwidth]{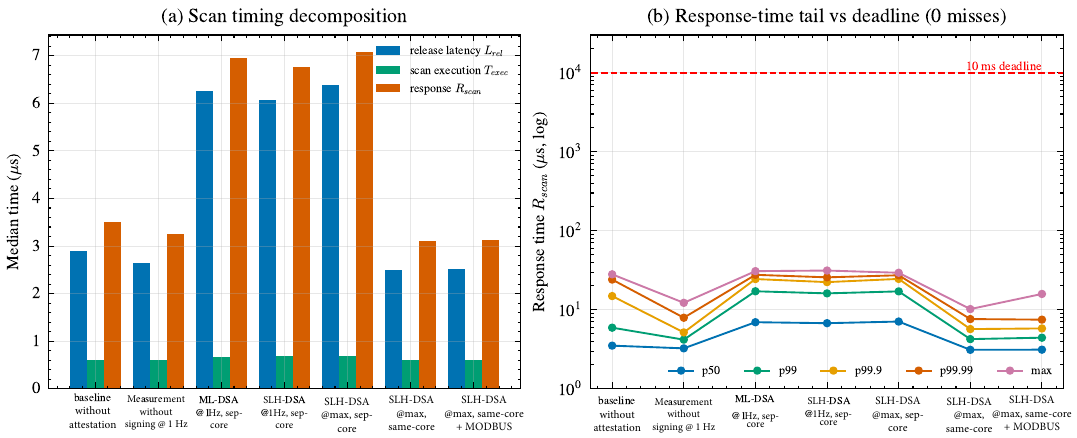}
\vspace{-.3 cm}
\caption{PLC scan response time under concurrent post-quantum signing. 
(a) Median release, execution, and response times; 
(b) response-time tail against the $10$\ms{} deadline. 
No deadline misses occur across $7\times10^5$ cycles..}
\label{fig:rt}
\vspace{-.6 cm}
\end{figure*}

Fig.~\ref{fig:rt} reports the timing results. We observe no deadline miss across 700{,}000 control cycles. Median response time ranges from $3.1$ to $7.1$\us{}, and the maximum response time reaches $31$\us{}. SLH-DSA-128f also meets the 10\ms{} deadline when signing continuously on the same core as the control task. Concurrent Modbus polling completes 49{,}862 transactions without a missed transaction.

The results show that concurrent post-quantum signing does not violate the timing requirements of the evaluated control workload, even under the conservative co-location configuration.

\FloatBarrier

\section{Conclusion}
We built and evaluated a controller-mediated post-quantum attestation system for OpenPLC. The protocol rejected the evaluated cryptographic and semantic-policy attacks, while the decoder completed a six-hour fuzzing campaign over 4.5 billion inputs without an observed crash or sanitizer violation. We also measured signature performance in process to remove CLI launch overhead from the cryptographic timings.

The multi-PLC evaluation showed that ML-DSA remained unsaturated at 3{,}630 att/s for 4{,}000 scheduled clients and exceeded 8{,}345 att/s in a separate flood test, while SLH-DSA-128f saturated at 87 att/s. Stateful signatures scaled when the controller used independent per-PLC keys, although throughput gains decreased as synchronous state-persistence costs became significant. A separate co-location experiment also observed no 10,ms deadline miss across 700{,}000 control cycles under real-time-priority scheduling.

The evaluation shows that post-quantum attestation performance depends on signature cost, per-PLC key concurrency, persistent-state management, and network conditions. The OpenPLC prototype demonstrates that controller-mediated attestation can support multi-PLC deployments while preserving the timing requirements of the evaluated control workload.



\begin{thebibliography}{00}
\bibitem{shor} Shor, P. W. (1997). Polynomial-Time Algorithms for Prime Factorization and Discrete Logarithms on a Quantum Computer. SIAM Journal on Computing, 26(5), 1484–1509.
\bibitem{cnsa2} National Security Agency, ``Announcing the Commercial National Security Algorithm Suite 2.0,'' CNSA~2.0, PP-22-1338, Sept. 2022.
\bibitem{stuxnet} R. Langner, "Stuxnet: Dissecting a Cyberwarfare Weapon," in IEEE Security \& Privacy, vol. 9, no. 3, pp. 49-51, May-June 2011.
\bibitem{fips204} National Institute of Standards and Technology (2024) Module-Lattice-Based Digital Signature Standard. (Department of Commerce, Washington, D.C.), Federal Information Processing Standards Publication (FIPS) NIST FIPS 204.
\bibitem{fips205} National Institute of Standards and Technology (2024) Stateless Hash-Based Digital Signature Standard. (Department of Commerce, Washington, D.C.), Federal Information Processing Standards Publication (FIPS) NIST FIPS 205.
\bibitem{sp800208} D.~Cooper \emph{et al.}, ``Recommendation for stateful hash-based signature
schemes,'' NIST SP~800-208, 2020.
\bibitem{rfc8554} D.~McGrew, M.~Curcio, and S.~Fluhrer, ``Leighton-Micali hash-based
signatures,'' RFC~8554, 2019.
\bibitem{rfc8391} A.~H\"{u}lsing \emph{et al.}, ``XMSS: eXtended Merkle signature scheme,''
RFC~8391, 2018.
\bibitem{hashsigs} Cisco Systems, ``hash-sigs: A full-featured implementation of LMS and HSS,''
open-source software.
\bibitem{openplc} T.~R. Alves \emph{et al.}, ``OpenPLC: An IEC~61131-3 compliant open source
industrial controller for cyber security research,'' \emph{Computers \& Security}, vol.~78,
pp.~364--379, 2018.
\bibitem{oqs} Stebila, D., Mosca, M. (2017). Post-quantum Key Exchange for the Internet and the Open Quantum Safe Project. In: Avanzi, R., Heys, H. (eds) Selected Areas in Cryptography – SAC 2016.
\bibitem{kampanakis} Kampanakis, P., Panburana, P., Daw, E., \& Van Geest, D. (2018). The Viability of Post-quantum X.509 Certificates.
\bibitem{liu18} Liu, X., Misoczki, R., \& Sastry, M. R. (2018). Remote Attestation for Low-End Prover Devices with Post-Quantum Capabilities. Proceedings of the Eighth ACM Conference on Data and Application Security and Privacy, 84–94. Presented at the Tempe, AZ, USA.
\bibitem{seda} Asokan, N., Brasser, F., Ibrahim, A., Sadeghi, A.-R., Schunter, M., Tsudik, G., \& Wachsmann, C. (2015). SEDA: Scalable Embedded Device Attestation. Proceedings of the 22nd ACM SIGSAC Conference on Computer and Communications Security, 964–975. 
\bibitem{sana} Ambrosin, M., Conti, M., Ibrahim, A., Neven, G., Sadeghi, A.-R., \& Schunter, M. (2016). SANA: Secure and Scalable Aggregate Network Attestation. Proceedings of the 2016 ACM SIGSAC Conference on Computer and Communications Security, 731–742.
\bibitem{alsabbagh24} W. Alsabbagh, C. Kim and P. Langendörfer, "Investigating the Security of OpenPLC: Vulnerabilities, Attacks, and Mitigation Solutions," in IEEE Access, vol. 12, pp. 11561-11583, 2024.
\bibitem{yoo19} Yoo, H., Ahmed, I. (2019). Control Logic Injection Attacks on Industrial Control Systems. In: Dhillon, G., Karlsson, F., Hedström, K., Zúquete, A. (eds) ICT Systems Security and Privacy Protection. SEC 2019. IFIP Advances in Information and Communication Technology, vol 562. Springer, Cham. 
\bibitem{basnight13} Basnight, Z., Butts, J., Lopez, J., \& Dube, T. (2013). Firmware modification attacks on programmable logic controllers. International Journal of Critical Infrastructure Protection, 6(2), 76–84.
\bibitem{wiggers24}
T.~Wiggers, K.~Bashiri, S.~K\"{o}lbl, J.~Goodman, and S.~Kousidis,
``Hash-based signatures: State and backup management,''
IETF Internet-Draft \texttt{draft-ietf-pquip-hbs-state-04},
Feb.\ 2026. 

\bibitem{alvesicss}
T. Alves, R. Das, and T. Morris, ‘Virtualization of Industrial Control System Testbeds for Cybersecurity’, in Proceedings of the 2nd Annual Industrial Control System Security Workshop, Los Angeles, CA, USA, 2016, pp. 10–14.

\bibitem{dasmulti}
R. Das, A. Werth and T. Morris, "A Multi-Layered Embedded Intrusion Detection Framework for Programmable Logic Controllers," 2025 IEEE 7th International Conference on Trust, Privacy and Security in Intelligent Systems, and Applications (TPS-ISA), Pittsburgh, PA, USA, 2025, pp. 419-426, doi: 10.1109/TPS-ISA67132.2025.00051.
\end{thebibliography}
\end{document}